\PassOptionsToPackage{tracking=false}{microtype}
\documentclass[11pt, logo, nonumbering]{preprint}
\usepackage{microtype}
\microtypesetup{tracking=false}
\usepackage{graphicx}
\usepackage{amsmath}
\usepackage{booktabs}
\usepackage{xcolor}
\definecolor{mydarkblue}{rgb}{0,0.08,0.45}
\usepackage[numbers,sort&compress]{natbib}
\usepackage[colorlinks=true,linkcolor=mydarkblue,citecolor=mydarkblue,filecolor=mydarkblue,urlcolor=mydarkblue]{hyperref}
\usepackage{xspace}
\usepackage{cleveref}
\usepackage{multirow}
\usepackage{enumitem}
\usepackage{flafter}
\usepackage{float}
\usepackage{placeins}
\usepackage{tikz}
\usepackage{pgfplots}
\pgfplotsset{compat=1.18}
\usetikzlibrary{positioning, fit, backgrounds, arrows.meta, calc}

\definecolor{gred}{RGB}{250, 210, 207}
\definecolor{coolblue1}{rgb}{0.91, 0.94, 0.98}
\definecolor{coolblue2}{rgb}{0.76, 0.85, 0.94}
\definecolor{coolblue3}{rgb}{0.54, 0.72, 0.87}
\definecolor{coolblue4}{rgb}{1, 1, 1}

\newcommand{\method}{\textbf{EvoFoundry}\xspace}
\hypersetup{
  pdftitle={EvoFoundry: Turning Experience into Enterprise Agent Capability},
  pdfauthor={Jielin Qiu et al.},
  pdfsubject={Experience-guided execution and model adaptation for enterprise agents},
  pdfkeywords={EvoFoundry, enterprise agents, experience-guided execution, experience consolidation, experience-guided retry, LoRA, Terminal-Bench 2.0}
}

\begin{document}

\title{EvoFoundry: Turning Experience into \mbox{Enterprise Agent Capability}}

\author{
Jielin Qiu, Flora Lan, Zhepeng Cen, Wenting Zhao, Liangwei Yang, Junming Yin, \\
Cheng Qian, Heng Wang, Weizhi Zhang, Roshan Ram, Akshara Prabhakar, \\
Honglu Zhou, Shelby Heinecke, Silvio Savarese, Huan Wang \\
~~~~\\
\textsuperscript{}Salesforce AI Research \\
}

\maketitle

\begin{abstract}
Enterprise agents need to improve through use: experience from a failed execution should help the next attempt, and accumulated verified experience should strengthen the underlying model. We present EvoFoundry, a two-stage framework for turning execution experience into enterprise agent capability. \emph{Experience-guided execution} uses a task-specific lesson from a failed trajectory and its feedback to guide a bounded retry with unchanged model parameters. \emph{Experience consolidation} curates verified successful and corrective trajectories into supervised examples for batch low-rank adaptation (LoRA), improving the model's behavior on the initial attempt. We study both stages on a fixed 50-task Terminal-Bench 2.0 development set. In historical GPT runs, experience-guided retry raises success from 76\% to 86\% for GPT-5.6-sol and from 80\% to 92\% for GPT-6.1-sol. Across three selected Qwen checkpoints, LoRA improves initial success by 2 to 4 percentage points; combining LoRA with retry yields the highest within-model success rates, at 68\%, 74\%, and 56\%. These results support a learning lifecycle for enterprise systems that need to improve while work continues: failure experience guides recovery without waiting for retraining, while accumulated verified experience strengthens the agent's ability to execute enterprise workflows through periodic model updates. EvoFoundry connects these two timescales, enabling operational experience to improve both recovery during execution and the agent's capability on the first attempt.
\end{abstract}

\section{Introduction}
\label{sec:intro}

Enterprise agents are expected to complete work through tools: inspect records, manipulate files, recover a database, or coordinate a sequence of actions~\cite{chen2026koa,qian2025userrl}. As workflows and configurations change, execution exposes missing assumptions and approaches that fail only when put into practice. These incidents are also opportunities to learn. An enterprise system that records an unsuccessful attempt but cannot use what happened leaves valuable experience disconnected from future behavior. The capability we seek is cumulative: operational feedback should help recover unfinished work and, over time, strengthen the agent's ability to carry out enterprise workflows.

Enterprise systems need to learn at two timescales. A failed workflow can expose mistaken assumptions about inputs, tool behavior, or system state; the next attempt should use that evidence without waiting for training. As verified trajectories accumulate, periodic adaptation should strengthen initial execution. These mechanisms connect recovery within the current task with the consolidation of operational experience into the agent's ability to carry out enterprise work.

We introduce \method, a framework for turning operational experience into enterprise agent capability through these two mechanisms.

\textbf{Stage 1: Experience-Guided Execution} uses a lesson derived from a failed execution and its observations to guide a new attempt. Model parameters remain fixed, allowing feedback about the task's inputs, tools, and environment to inform recovery immediately, including when model weights are unavailable for training.

\textbf{Stage 2: Experience Consolidation} targets the agent's initial ability to execute enterprise work. Verified successful tool-use sequences and effective corrections are accumulated as supervised examples for batch LoRA adaptation. This consolidates workflow experience into the initial policy, aiming to reduce dependence on receiving the same correction after failure. The adapted model can still use Stage 1 on its remaining failures.

We study these mechanisms on a fixed set of 50 Terminal-Bench 2.0 tasks~\cite{terminalbench2025}, spanning workflows such as Git, database recovery, configuration, numerical computation, and file processing. Three Qwen models support a comparison of four conditions: base, base with retry, LoRA, and LoRA with retry. Two historical GPT model aliases provide additional evidence for experience-guided execution without model training. The experiments ask whether failure feedback helps recover unfinished tasks, whether consolidating verified workflow experience improves initial execution, and whether the two remain complementary.

This report contributes:
\begin{enumerate}[leftmargin=*,itemsep=2pt]
\item \method, a two-stage enterprise learning framework that connects recovery from execution failures with periodic consolidation of verified workflow experience into capability for initial task execution.
\item An implementation that pairs experience-guided retry with supervised LoRA on curated execution trajectories, measuring initial task success separately from recovery with additional guidance and interaction.
\item A five-model, 50-task development study measuring the contribution of each stage and their combination, with task identities, training settings, and retry budgets.
\end{enumerate}

\section{Method}
\label{sec:method}

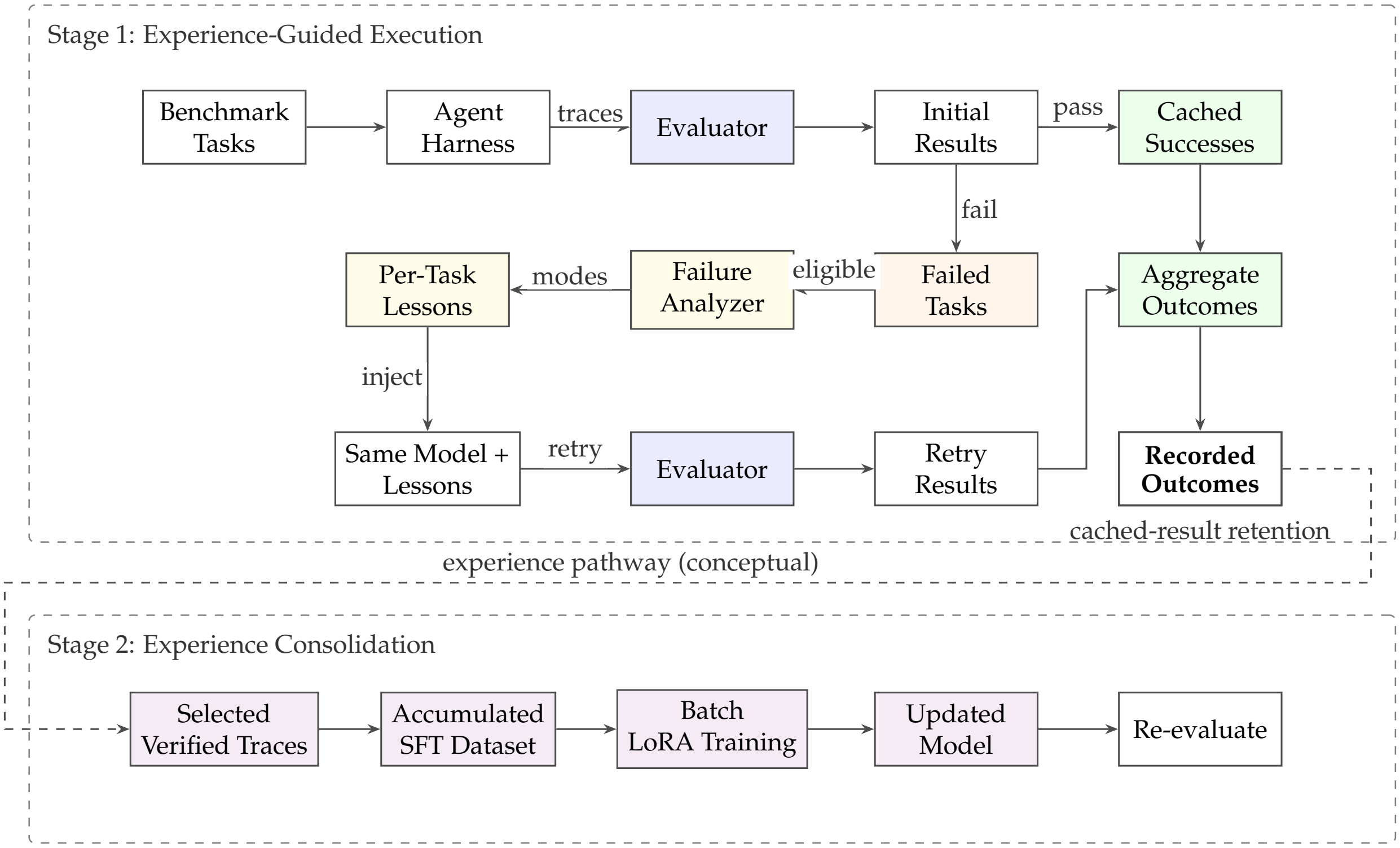
\begin{figure}[!ht]
    \centering
    \resizebox{\textwidth}{!}{
    \begin{tikzpicture}[
        every node/.style={font=\footnotesize},
        box/.style={draw=black!70, fill=white, minimum height=0.9cm, minimum width=2.0cm,
                    align=center, line width=0.6pt, font=\footnotesize},
        accentbox/.style={box, fill=#1},
        region/.style={draw=black!50, dashed, rounded corners=2pt, inner sep=10pt, line width=0.5pt},
        regionlbl/.style={font=\footnotesize, text=black!80, anchor=north west},
        arr/.style={-{Stealth[length=4.5pt,width=3.5pt]}, line width=0.6pt, draw=black!70},
        elbl/.style={font=\footnotesize, text=black!80, fill=white, inner sep=1.5pt},
    ]
    
    \node[region, minimum width=16.8cm, minimum height=6.6cm] (s1) at (7.5, 0.2) {};
    \node[regionlbl] at ([shift={(3pt,-3pt)}]s1.north west) {Stage 1: Experience-Guided Execution};
    
    \node[box] (tasks) at (1.5, 2.0) {Benchmark\\Tasks};
    \node[box] (agent) at (4.5, 2.0) {Agent\\Harness};
    \node[accentbox=blue!8] (eval) at (7.5, 2.0) {Evaluator};
    \node[box] (results) at (10.5, 2.0) {Initial\\Results};
    
    \draw[arr] (tasks) -- (agent);
    \draw[arr] (agent) -- node[elbl, above] {traces} (eval);
    \draw[arr] (eval) -- (results);
    
    \node[accentbox=green!8] (passed) at (13.5, 2.0) {Cached\\Successes};
    \draw[arr] (results) -- node[elbl, above] {pass} (passed);
    
    \node[accentbox=orange!8] (failed) at (10.5, 0.0) {Failed\\Tasks};
    \draw[arr] (results) -- node[elbl, right] {fail} (failed);
    
    \node[accentbox=yellow!10] (analyzer) at (7.5, 0.0) {Failure\\Analyzer};
    \node[accentbox=yellow!10] (lessons) at (4.0, 0.0) {Per-Task\\Lessons};
    
    \draw[arr] (failed) -- node[elbl, above] {eligible} (analyzer);
    \draw[arr] (analyzer) -- node[elbl, above] {modes} (lessons);
    
    \node[box] (agent2) at (4.0, -2.2) {Same Model +\\Lessons};
    \node[accentbox=blue!8] (eval2) at (7.5, -2.2) {Evaluator};
    \node[box] (retryres) at (10.5, -2.2) {Retry\\Results};
    
    \draw[arr] (lessons) -- node[elbl, left] {inject} (agent2);
    \draw[arr] (agent2) -- node[elbl, above, pos=0.5] {retry} (eval2);
    \draw[arr] (eval2) -- (retryres);
    
    \node[accentbox=green!8] (merge) at (13.5, 0.0) {Aggregate\\Outcomes};
    \draw[arr] (passed) -- (merge);
    \draw[arr] (retryres.east) -- (12.1, -2.2) -- (12.1, 0.0) -- (merge.west);
    
    \node[box, line width=0.7pt, draw=black!70] (output) at (13.5, -2.2) {\textbf{Recorded}\\[-1pt]\textbf{Outcomes}};
    \draw[arr, line width=0.6pt] (merge) -- (output);
    
    \node[font=\footnotesize, text=black!80, align=center] at (13.5, -2.95) {cached-result retention};
    
    \node[region, minimum width=16.8cm, minimum height=2.8cm] (s2) at (7.5, -5.4) {};
    \node[regionlbl] at ([shift={(3pt,-3pt)}]s2.north west) {Stage 2: Experience Consolidation};
    
    \node[accentbox=violet!8] (s2traces) at (1.5, -5.4) {Selected\\Verified Traces};
    \node[accentbox=violet!8] (s2sft) at (4.5, -5.4) {Accumulated\\SFT Dataset};
    \node[accentbox=violet!8] (s2lora) at (7.5, -5.4) {Batch\\LoRA Training};
    \node[accentbox=violet!8] (s2model) at (10.5, -5.4) {Updated\\Model};
    \node[box] (s2eval) at (13.5, -5.4) {Re-evaluate};
    
    \draw[arr] (s2traces) -- (s2sft);
    \draw[arr] (s2sft) -- (s2lora);
    \draw[arr] (s2lora) -- (s2model);
    \draw[arr] (s2model) -- (s2eval);
    
    \draw[arr, dashed] (output.east) -- (15.6, -2.2) -- (15.6, -3.6) -- (-1.2, -3.6)
        -- (-1.2, -5.4) -- (s2traces.west);
    \node[elbl, above] at (6.5, -3.6) {experience pathway (conceptual)};
    
    \end{tikzpicture}
    }
    \caption{\method framework for turning execution experience into enterprise agent capability. Stage~1 uses task-specific failure lessons to guide eligible retries with fixed model weights, retaining verified initial successes. Stage~2 curates successful and corrective workflow trajectories for batch LoRA, aiming to strengthen initial task execution through accumulated verified experience; the updated policy is evaluated afresh. Dashed arrows show the conceptual connection between stages; the evaluated training data were curated with human/agent assistance from development runs (Section~\ref{sec:lora}).}
    \label{fig:pipeline}
    \end{figure}

\method treats execution as evidence about how work is performed: observations, tool actions, and verifier feedback. In the enterprise learning lifecycle, a failed trajectory becomes guidance for recovery, while selected verified trajectories become examples for improving initial workflow execution. Stage 1 changes guidance with fixed parameters; Stage 2 consolidates accumulated examples into the policy used before any retry lesson is supplied. Figure~\ref{fig:pipeline} shows these paths from execution experience to enterprise agent capability.

\subsection{Stage 1: Experience-Guided Execution}
\label{sec:retry}

The first opportunity to learn arrives when an attempt fails. The experience-guided retry procedure uses the failed trajectory, observations, and verifier feedback to prepare a task-specific lesson. A lesson summarizes the task, the unsuccessful approach, relevant evidence, and guidance for a new attempt. It can, for example, direct the agent to inspect an input it overlooked, revise an invalid assumption, or validate an artifact before finishing. The lesson is supplied to the same model in a fresh attempt; model weights remain unchanged. Feedback about the task's inputs, environment, and validation requirements can therefore guide recovery without waiting for a model update.

In the Qwen comparisons, each retry uses the corresponding policy's own failed execution. The base and adapted models therefore receive lessons derived from their respective first attempts. Each eligible failure receives a separate instruction file and at most one retry. Verified initial successes are retained, concentrating the additional interaction on tasks that remain unsuccessful.

Lessons are prepared with human/agent-assisted inspection of trajectories and verifier feedback. Historical diagnostic preparation sometimes included detailed verifier expectations, making benchmark-specific supervision a potential contributor to recovery. The evaluated implementation uses task-specific lessons; Section~\ref{sec:discussion} discusses extending their generation and reuse.

\subsection{Stage 2: Experience Consolidation}
\label{sec:lora}

Enterprise learning should strengthen initial workflow execution as well as recovery. Stage 2 curates verified trajectories, preserving observations and tool actions associated with successful outcomes. Initial successes and effective corrections provide candidate examples; selected traces of already solved tasks can provide retention examples. A batch LoRA update consolidates these behaviors into the model used for task execution. Its effect is measured on fresh attempts before any task-specific retry lesson is supplied.

We preserve the Terminus-2 response structure when constructing supervised examples and train adapters with MS-SWIFT~\cite{msswift2024}. LoRA~\cite{hu2022lora} represents learned changes through low-rank parameter updates. Training datasets, target modules, and schedules are specific to each selected model. Human/agent assistance is used for example selection and corrective-trace preparation. Training examples are curated from development trajectories, with a separate selection process from the retries in the final matched comparison.

In the proposed enterprise learning lifecycle, consolidation follows the accumulation of a useful batch of verified workflow examples. The experiments evaluate selected batch updates, with training decisions made during development. Each selected checkpoint is evaluated afresh on all 50 tasks before its own failures receive Stage~1 guidance. This separates initial workflow execution learned through consolidation from the remaining opportunity for recovery.

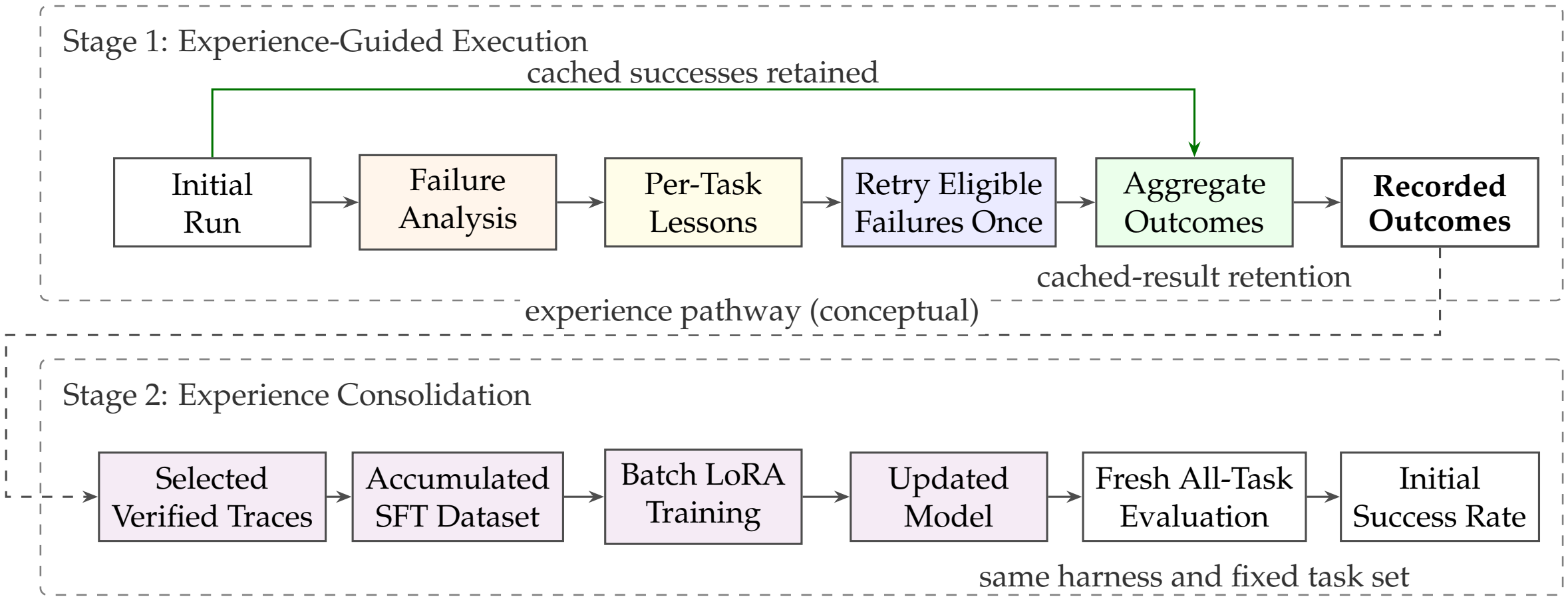
\begin{figure}[htbp]
\centering
\resizebox{0.95\textwidth}{!}{
\begin{tikzpicture}[
    every node/.style={font=\footnotesize},
    box/.style={draw=black!70, fill=white, minimum height=0.9cm, minimum width=2.0cm,
                align=center, line width=0.6pt, font=\footnotesize},
    accentbox/.style={box, fill=#1},
    region/.style={draw=black!50, dashed, rounded corners=2pt, inner sep=10pt, line width=0.5pt},
    regionlbl/.style={font=\footnotesize, text=black!80, anchor=north west},
    arr/.style={-{Stealth[length=4.5pt,width=3.5pt]}, line width=0.6pt, draw=black!70},
    elbl/.style={font=\footnotesize, text=black!80, fill=white, inner sep=1.5pt},
    note/.style={font=\footnotesize, text=black!80, align=center},
]

\node[region, minimum width=15.5cm, minimum height=3.0cm] (s1) at (7, 2.5) {};
\node[regionlbl] at ([shift={(3pt,-3pt)}]s1.north west) {Stage 1: Experience-Guided Execution};

\node[box] (s1base) at (1.0, 2.0) {Initial\\Run};
\node[accentbox=orange!8] (s1fail) at (3.5, 2.0) {Failure\\Analysis};
\node[accentbox=yellow!10] (s1lesson) at (6.0, 2.0) {Per-Task\\Lessons};
\node[accentbox=blue!8] (s1retry) at (8.5, 2.0) {Retry Eligible\\Failures Once};
\node[accentbox=green!8] (s1merge) at (11.0, 2.0) {Aggregate\\Outcomes};
\node[box, line width=0.7pt] (s1out) at (13.5, 2.0) {\textbf{Recorded}\\[-1pt]\textbf{Outcomes}};

\draw[arr] (s1base) -- (s1fail);
\draw[arr] (s1fail) -- (s1lesson);
\draw[arr] (s1lesson) -- (s1retry);
\draw[arr] (s1retry) -- (s1merge);
\draw[arr, line width=0.6pt] (s1merge) -- (s1out);

\draw[arr, draw=green!45!black] (s1base.north) -- (1.0, 3.15)
    -- node[elbl, above] {cached successes retained} (11.0, 3.15) -- (s1merge.north);

\node[note, align=center] at (11.0, 1.25) {cached-result retention};

\node[region, minimum width=15.5cm, minimum height=2.4cm] (s2) at (7, -0.8) {};
\node[regionlbl] at ([shift={(3pt,-3pt)}]s2.north west) {Stage 2: Experience Consolidation};

\node[accentbox=violet!8] (s2trace) at (1.0, -1.0) {Selected\\Verified Traces};
\node[accentbox=violet!8] (s2data) at (3.5, -1.0) {Accumulated\\SFT Dataset};
\node[accentbox=violet!8] (s2lora) at (6.0, -1.0) {Batch LoRA\\Training};
\node[accentbox=violet!8] (s2model) at (8.5, -1.0) {Updated\\Model};
\node[box] (s2eval) at (11.0, -1.0) {Fresh All-Task\\Evaluation};
\node[box] (s2compare) at (13.5, -1.0) {Initial\\Success Rate};

\draw[arr] (s2trace) -- (s2data);
\draw[arr] (s2data) -- (s2lora);
\draw[arr] (s2lora) -- (s2model);
\draw[arr] (s2model) -- (s2eval);
\draw[arr] (s2eval) -- (s2compare);

\draw[arr, dashed] (s1out.south) -- (13.5, 0.65) -- (-1.1, 0.65)
    -- (-1.1, -1.0) -- (s2trace.west);
\node[elbl, above] at (6.5, 0.65) {experience pathway (conceptual)};

\node[note, align=center] at (11.0, -1.8) {same harness and fixed task set};

\end{tikzpicture}
}
\caption{Two timescales of learning for enterprise workflow execution in \method. Stage~1 uses failure lessons and bounded retries to improve task completion while model weights remain fixed. Stage~2 uses selected verified trajectories to adapt the model to the workflows from which experience was collected; fresh initial success measures the adapted policy before retry. The dashed path indicates the conceptual flow of experience between stages (Section~\ref{sec:lora}).}
\label{fig:two_stage}
\end{figure}

\subsection{Execution and Experience Collection}

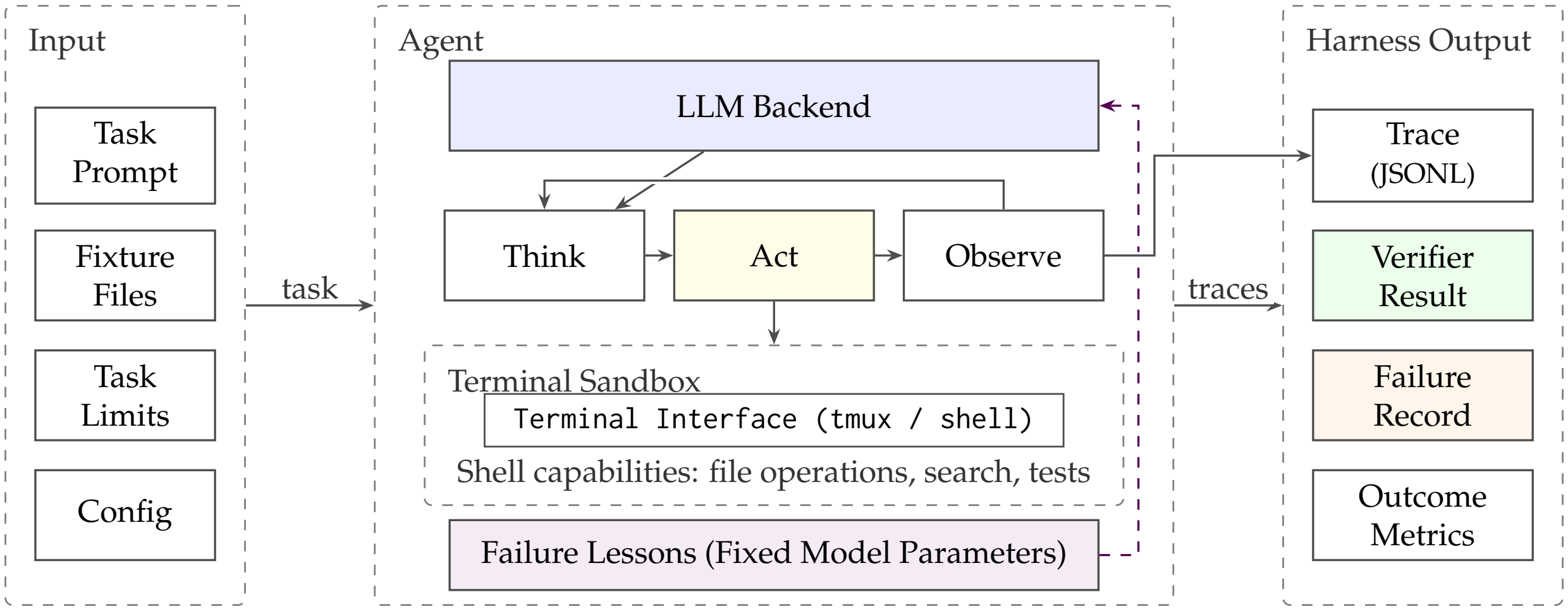
\begin{figure}[htbp]
\centering
\resizebox{\textwidth}{!}{
\begin{tikzpicture}[
    every node/.style={font=\footnotesize},
    box/.style={draw=black!70, fill=white, minimum height=0.9cm, minimum width=2.0cm,
                align=center, line width=0.6pt, font=\footnotesize},
    accentbox/.style={box, fill=#1},
    toolbox/.style={draw=black!70, fill=white, minimum height=0.65cm, minimum width=1.5cm,
                    align=center, line width=0.5pt, font=\footnotesize\ttfamily},
    region/.style={draw=black!50, dashed, rounded corners=2pt, inner sep=10pt, line width=0.5pt},
    regionlbl/.style={font=\footnotesize, text=black!80, anchor=north west},
    arr/.style={-{Stealth[length=4.5pt,width=3.5pt]}, line width=0.6pt, draw=black!70},
    elbl/.style={font=\footnotesize, text=black!80, fill=white, inner sep=1.5pt},
]

\node[region, minimum width=2.4cm, minimum height=6.0cm] (rinput) at (0, 0) {};
\node[regionlbl] at ([shift={(3pt,-3pt)}]rinput.north west) {Input};

\node[box, minimum width=1.8cm] (prompt) at (0, 1.5) {Task\\Prompt};
\node[box, minimum width=1.8cm] (files) at (0, 0.3) {Fixture\\Files};
\node[box, minimum width=1.8cm] (limits) at (0, -0.9) {Task\\Limits};
\node[box, minimum width=1.8cm] (config) at (0, -2.1) {Config};

\node[region, minimum width=8.0cm, minimum height=6.0cm] (ragent) at (6.5, 0) {};
\node[regionlbl] at ([shift={(3pt,-3pt)}]ragent.north west) {Agent};

\node[accentbox=blue!8, minimum width=6.5cm, minimum height=0.9cm] (llm) at (6.5, 2.0) {LLM Backend};

\node[box] (think) at (4.2, 0.5) {Think};
\node[accentbox=yellow!10] (act) at (6.5, 0.5) {Act};
\node[box] (observe) at (8.8, 0.5) {Observe};

\draw[arr] (llm) -- (think);
\draw[arr] (think) -- (act);
\draw[arr] (act) -- (observe);
\draw[arr, preaction={draw=white, line width=2pt}] (observe.north)
    -- (8.8, 1.25) -- (4.2, 1.25) -- (think.north);

\node[region, minimum width=7.0cm, minimum height=1.6cm, fill=white] (tools) at (6.5, -1.2) {};
\node[regionlbl] at ([shift={(3pt,-3pt)}]tools.north west) {Terminal Sandbox};

\node[toolbox, minimum width=5.8cm, minimum height=0.5cm] (terminal) at (6.5, -1.15) {Terminal Interface (tmux / shell)};
\node[font=\footnotesize, text=black!80] at (6.5, -1.7) {Shell capabilities: file operations, search, tests};

\draw[arr] (act) -- (tools);

\node[accentbox=violet!8, minimum width=6.5cm, minimum height=0.7cm] (memory) at (6.5, -2.5) {Failure Lessons (Fixed Model Parameters)};
\draw[arr, dashed, draw=violet!65!black] (memory.east) -- (10.15, -2.5)
    -- (10.15, 2.0) -- (llm.east);

\node[region, minimum width=2.8cm, minimum height=6.0cm] (routput) at (13.0, 0) {};
\node[regionlbl] at ([shift={(3pt,-3pt)}]routput.north west) {Harness Output};

\node[box, minimum width=2.2cm] (trace) at (13.0, 1.5) {Trace\\{\scriptsize(JSONL)}};
\node[accentbox=green!8, minimum width=2.2cm] (vresult) at (13.0, 0.3) {Verifier\\Result};
\node[accentbox=orange!8, minimum width=2.2cm] (frecord) at (13.0, -0.9) {Failure\\Record};
\node[box, minimum width=2.2cm] (metrics) at (13.0, -2.1) {Outcome\\Metrics};

\draw[arr] (rinput) -- node[elbl, above] {task} (ragent);
\draw[arr, preaction={draw=white, line width=2pt}] (observe.east) -- ++(0.5,0) |- (trace.west);
\draw[arr] (ragent) -- node[elbl, above] {traces} (routput);

\end{tikzpicture}
}
\caption{\method execution architecture. The solver interacts with an isolated task environment through a persistent terminal interface. Shell commands provide file operations, search, and tests; the harness records trajectories, verifier feedback, and outcomes to support workflow failure diagnosis and experience selection. Task-specific lessons guide eligible retries while model parameters remain fixed, allowing recovery guidance to change before the next model update.}
\label{fig:architecture}
\end{figure}

The solver is Harbor's Terminus-2 agent. A model receives task instructions and terminal observations, then emits structured responses containing analysis, a plan, shell commands, and a task-completion indicator. Commands execute in the task's Docker environment through a persistent terminal session. Harbor runs the verifier and records trajectories, rewards, and completion metadata. These records connect the work performed to its outcome, supporting failure diagnosis, lesson preparation, and selection of verified trajectories for consolidation. Figure~\ref{fig:architecture} shows the execution architecture.

Task success is determined by the benchmark's binary verifier reward. Missing, nonbinary, or unfinished outcomes are treated as unresolved; a provider refusal recorded with an unsuccessful outcome counts as a task failure. All reported Qwen comparisons have resolved scores.

\FloatBarrier
\subsection{Measuring the Two Forms of Learning}

We compare four conditions: base $B$, base with retry $B+R$, LoRA $L$, and LoRA with retry $L+R$. Here $R$ denotes experience-guided retry, the implementation of Stage~1. The initial LoRA score measures workflow execution after consolidation and before corrective guidance. A score after retry measures completion with additional guidance and interaction. For enterprise agents, these scores distinguish work completed on the first attempt from unfinished work recovered using failure feedback.

\Needspace{10\baselineskip}
For a fixed task set $\mathcal{T}$ and model condition $a$, let $s_{a,i}\in\{0,1\}$ be the verified first-attempt outcome of task $i$. Define the success set $\mathcal{P}_a$ and failure set $\mathcal{F}_a$. An eligible failed task receives at most one retry, with outcome $r_{a,i}$. The composed outcome is
\begin{equation}
 c_{a,i} =
 \begin{cases}
  1, & i\in\mathcal{P}_a,\\
  r_{a,i}, & i\in\mathcal{F}_a\text{ and a retry is completed},\\
  0, & i\in\mathcal{F}_a\text{ and retry is excluded}.
 \end{cases}
\end{equation}
The composed score is reported after all scheduled retries have resolved. A deliberately excluded retry, such as the historical GPT provider-blocked task, leaves the task unsuccessful; an unfinished scheduled retry leaves the comparison incomplete.

The initial score is $S_a=\sum_i s_{a,i}$, the number of newly solved tasks is $G_a=\sum_{i\in\mathcal{F}_a}c_{a,i}$, and the final score is $C_a=S_a+G_a$. Retaining initial successes ensures $C_a\geq S_a$; a strict gain requires successful recovery. The three aggregate relations sought in the development comparison are
\begin{equation}
 S_L>S_B,\qquad C_B>S_B,\qquad
 C_L>\max(S_B,C_B,S_L).
\label{eq:orderings}
\end{equation}
These relations correspond to stronger initial execution on the evaluated tasks, better completion through failure feedback without parameter updates, and the value of combining both mechanisms in an enterprise learning lifecycle. They serve as checkpoint-selection targets for this development study. Each reported Qwen row evaluates one selected checkpoint and its matched control across all 50 tasks.

\paragraph{Preserving completed work.}
For every initially successful task, $c_{a,i}=s_{a,i}=1$, so the composed record retains all verified initial successes without re-executing them under a retry prompt. This preserves completed outcomes; measuring the updated model's competence requires fresh execution after training. An operational system would also need to preserve the completed artifacts associated with those outcomes.

\paragraph{Retry budget.}
The initial policy receives one attempt per task; experience-guided execution permits a second attempt on eligible failures. We report initial and composed scores separately because the latter includes both task-specific guidance and additional interaction. A matched unguided-retry control would be needed to estimate their separate contributions.

\section{Experimental Setup}
\label{sec:setup}

\subsection{Fixed 50-Task Development Set}

We use a fixed convenience sample of 50 Terminal-Bench 2.0 tasks, chosen for varied terminal workflows and manageable execution time. Appendix~\ref{app:tasks} lists all task identifiers and their timeout multipliers. The sample supports development across these workflows and is not intended to represent the full benchmark.

All five models use the same 50 tasks and the same success-rate denominator. These tasks also inform diagnostics, training, and checkpoint selection, making this an in-domain development evaluation.

\subsection{Models, Serving, and Budgets}

The GPT experiments use the provider service aliases \texttt{gpt-5.6-sol} and \texttt{gpt-6.1-sol}. These historical service identifiers do not pin immutable model revisions. We evaluate experience-guided execution for these models; model adaptation is evaluated with the Qwen models.

The open-model conditions are Qwen3.6-35B-A3B~\cite{qwen2026qwen36}, Qwen3.8-27B~\cite{qwen2026qwen38}, and Qwen3-Coder-Next~\cite{qwen2026codernext}. The selected Qwen3.6 adapter is served as a merged model; Qwen3.8 and Qwen3-Coder-Next use native adapter formats. The Qwen3-Coder-Next comparison holds serving topology fixed at tensor-parallel size 1, pipeline-parallel size 2 (TP1/PP2) for both base and adapted models. Historical Qwen3-Coder-Next measurements used TP2 and form a separate comparison. Recorded general-model configurations disable thinking to maintain the required response format.

Each task uses its official time limit multiplied by either $1$ or $5$, as listed in Appendix~\ref{app:tasks}. These task-specific limits are held fixed across the compared conditions and eligible retries.

The Qwen evaluation protocol uses a 32,768-token context budget, at most 4,096 generated tokens per model call, and a 256-token safety reserve. Context management also reserves 10,240 tokens for summarization. These settings govern individual calls and context management; total task interaction is bounded by the task time limit. A retry receives the same per-attempt time limit and therefore adds interaction budget. Qwen training and local serving use H200 GPUs. Historical GPT runs were collected separately, with tasks executed in Docker. Runtime and cost were not controlled across model families.

\subsection{Experience Consolidation Data}
\label{sec:training}

Qwen3.8 uses 511 supervised examples or trajectory segments, comprising 200 corrective and 311 retention examples across 42 tasks. Qwen3-Coder-Next uses 496 examples across 37 tasks. These example counts describe the training corpora drawn from development experience, while evaluation uses the fixed set of 50 tasks. Appendix~\ref{app:training} provides the training settings and adapter configurations.

\subsection{Evaluation Protocol}

For each Qwen model, the base model and one selected LoRA checkpoint are evaluated on all 50 tasks. Every initial failure receives exactly one retry under the same model condition, using guidance prepared from that condition's own failed execution. Initial successes are retained without another attempt. The Qwen evaluations comprise 300 initial attempts and 143 retries, with binary outcomes available for all 443 phases.

The GPT results come from historical runs on the same 50 tasks, collected separately from the Qwen evaluations. For each GPT model, \texttt{vulnerable-secret} was blocked by the provider and received no retry; it remains an unsuccessful task. These runs support within-model comparisons of initial execution and experience-guided retry under their recorded protocols.

We report one run per condition. Training recipes and checkpoints were selected during development using the relations in Equation~\ref{eq:orderings}. Each adapter condition uses a single checkpoint across the entire task set. The results describe these selected configurations rather than averages across training runs or candidate checkpoints.

\section{Results}
\label{sec:results}

\subsection{Evidence for the Two Learning Stages}

\begin{figure}[htbp]
\centering
\begin{minipage}[t]{0.36\textwidth}
\centering
{\small\bfseries (a) GPT models}\par\smallskip
\begin{tikzpicture}
\begin{axis}[
    width=\linewidth,
    height=6.0cm,
    ybar,
    bar width=11pt,
    ylabel={Success rate (\%)},
    ylabel style={font=\footnotesize},
    symbolic x coords={G56,G61},
    xtick=data,
    xticklabels={GPT-5.6-sol,GPT-6.1-sol},
    xticklabel style={font=\scriptsize, align=center},
    ymin=0, ymax=103,
    ytick={0,20,40,60,80,100},
    tick label style={font=\scriptsize},
    axis lines=left,
    enlarge x limits=0.45,
    legend style={at={(0.5,1.03)}, anchor=south, legend columns=1,
        font=\scriptsize, draw=none, fill=none},
    every axis plot/.append style={line width=0.4pt},
    nodes near coords={\pgfmathprintnumber[fixed,precision=0]{\pgfplotspointmeta}\%},
    nodes near coords style={font=\scriptsize, anchor=south},
]
\addplot[fill=blue!20, draw=blue!70] coordinates {(G56,76) (G61,80)};
\addplot[fill=blue!60, draw=blue!80!black] coordinates {(G56,86) (G61,92)};
\legend{Baseline,Baseline + $R$}
\end{axis}
\end{tikzpicture}
\end{minipage}\hfill
\begin{minipage}[t]{0.61\textwidth}
\centering
{\small\bfseries (b) Qwen models}\par\smallskip
\begin{tikzpicture}
\begin{axis}[
    width=\linewidth,
    height=6.0cm,
    ybar,
    bar width=13pt,
    symbolic x coords={Q36,Q38,Next},
    xtick=data,
    xticklabels={\shortstack{Qwen3.6\\35B-A3B},\shortstack{Qwen3.8\\27B},\shortstack{Qwen3-Coder-\\Next}},
    xticklabel style={font=\scriptsize, align=center},
    ymin=0, ymax=103,
    ytick={0,20,40,60,80,100},
    tick label style={font=\scriptsize},
    axis lines=left,
    enlarge x limits=0.24,
    legend style={at={(0.5,1.03)}, anchor=south, legend columns=2,
        font=\scriptsize, draw=none, fill=none, /tikz/every even column/.append style={column sep=6pt}},
    every axis plot/.append style={line width=0.4pt},
    nodes near coords={\pgfmathprintnumber[fixed,precision=0]{\pgfplotspointmeta}\%},
    nodes near coords style={font=\scriptsize, anchor=south},
]
\addplot[fill=blue!20, draw=blue!70] coordinates {(Q36,54) (Q38,56) (Next,42)};
\addplot[fill=blue!60, draw=blue!80!black] coordinates {(Q36,62) (Q38,70) (Next,50)};
\addplot[fill=orange!25, draw=orange!75!black] coordinates {(Q36,56) (Q38,60) (Next,46)};
\addplot[fill=orange!75, draw=orange!85!black] coordinates {(Q36,68) (Q38,74) (Next,56)};
\legend{Baseline,Baseline + $R$,LoRA,LoRA + $R$}
\end{axis}
\end{tikzpicture}
\end{minipage}
\caption{Success rates on the fixed 50-task development set; two percentage points equal one task. $R$ denotes experience-guided retry, and LoRA+$R$ combines both stages of \method. Retries add a lesson-guided attempt on eligible failures while retaining initial successes. Qwen comparisons use the matched conditions in Table~\ref{tab:model}; historical GPT results provide descriptive reference points under their recorded protocols (Section~\ref{sec:setup}).}
\label{fig:model}
\end{figure}
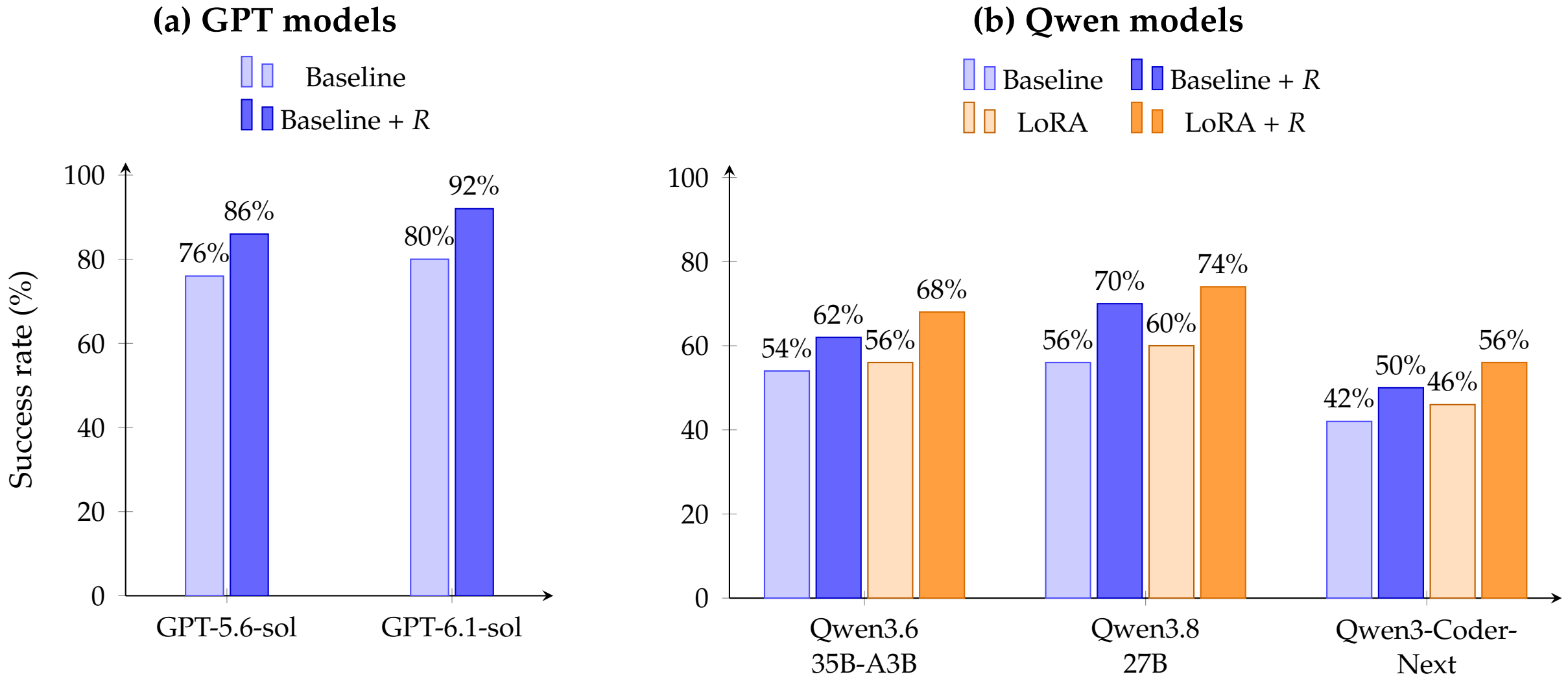

The four-condition comparison examines two enterprise learning needs: recovering failed executions without waiting for a model update, and improving initial execution from accumulated verified workflow experience. It also tests whether consolidation and recovery remain complementary. Table~\ref{tab:model} and Figure~\ref{fig:model} report the corresponding measurements on the same 50 development tasks.

\begin{table}[htbp]
\centering
\small
\setlength{\tabcolsep}{4pt}
\caption{Main results on the fixed 50-task development set. Cells show success rates. LoRA+$R$ combines both stages of \method; the GPT rows evaluate only experience-guided execution. Each Qwen row uses one whole checkpoint; bold marks the highest observed condition within each model. GPT adapter conditions were not evaluated. Retried columns include an additional attempt budget on failures.}
\label{tab:model}
\begin{tabular}{lcccc}
\toprule
\textbf{Model} & \textbf{Base} & \textbf{Base+$R$} & \textbf{LoRA} & \textbf{LoRA+$R$} \\
\midrule
GPT-5.6-sol & 76\% & \textbf{86\%} & -{}- & -{}- \\
GPT-6.1-sol & 80\% & \textbf{92\%} & -{}- & -{}- \\
\midrule
Qwen3.6-35B-A3B & 54\% & 62\% & 56\% & \textbf{68\%} \\
Qwen3.8-27B & 56\% & 70\% & 60\% & \textbf{74\%} \\
Qwen3-Coder-Next & 42\% & 50\% & 46\% & \textbf{56\%} \\
\bottomrule
\end{tabular}
\end{table}

\paragraph{Experience-guided execution without model updates.}
Failure-guided retry raises historical GPT-5.6-sol success from 76\% to 86\% and GPT-6.1-sol from 80\% to 92\%. With fixed Qwen base-model parameters, it raises success from 54\% to 62\%, 56\% to 70\%, and 42\% to 50\% for Qwen3.6, Qwen3.8, and Qwen3-Coder-Next, respectively. These scores measure completion across up to two attempts with additional guidance and interaction, illustrating recovery from execution feedback without requiring a model update.

\paragraph{Consolidating workflow experience into initial capability.}
The selected LoRA checkpoints improve fresh initial success from 54\% to 56\% for Qwen3.6, 56\% to 60\% for Qwen3.8, and 42\% to 46\% for Qwen3-Coder-Next. Measured before any retry lesson, these development gains illustrate the enterprise role of consolidation: using accumulated verified workflow experience to strengthen the agent's initial execution.

\paragraph{Combining the two stages.}
Applying failure-guided retry to each adapted model yields success rates of 68\%, 74\%, and 56\%, the highest condition within each selected Qwen row. These exceed base with retry by six, four, and six percentage points, respectively. The results connect improved initial execution with recovery of remaining failures: consolidating workflow experience remains useful when failure-guided execution is also available. All three relations in Equation~\ref{eq:orderings} hold for the selected checkpoints, supporting these complementary roles at the aggregate level on this development set.

\subsection{Retry Recovery and Additional Attempts}

\begin{table}[H]
\centering
\small
\caption{Qwen retry outcomes. Each condition retries its own initial failures once. Recovery is the fraction of retries that produce a newly verified success.}
\label{tab:retry}
\begin{tabular}{llccc}
\toprule
\textbf{Model} & \textbf{Arm} & \textbf{Retries} & \textbf{New successes} & \textbf{Recovery} \\
\midrule
Qwen3.6 & Base & 23 & 4 & 17.4\% \\
 & LoRA & 22 & 6 & 27.3\% \\
Qwen3.8 & Base & 22 & 7 & 31.8\% \\
 & LoRA & 20 & 7 & 35.0\% \\
Qwen3-Coder-Next & Base & 29 & 4 & 13.8\% \\
 & LoRA & 27 & 5 & 18.5\% \\
\bottomrule
\end{tabular}
\end{table}

The baseline and adapter conditions have different failure sets, so their recovery percentages are descriptive and are not a controlled comparison on identical retry inputs. The Qwen evaluations use 100 initial attempts per model plus 45, 42, and 56 retries, respectively. Passing first-attempt tasks contribute their existing successful outcome without consuming a retry.

\section{Discussion and Limitations}
\label{sec:discussion}

\paragraph{Why enterprise learning needs both stages.}
An enterprise agent can encounter a useful correction before there is enough curated experience to justify a model update. Experience-guided execution makes that correction actionable for the failed workflow while the model remains fixed. As verified successful and corrective trajectories accumulate, consolidation provides a separate opportunity to strengthen initial execution. \method connects these operational needs: recovery from an individual failure and periodic consolidation of workflow experience into enterprise agent capability.

\paragraph{Evaluation scope.}
The experiments implement the two learning mechanisms in an assisted development workflow. Human/agent assistance contributes to lesson preparation and training-data curation, and the same tasks inform training examples, recipe development, and checkpoint selection. This selection can favor successful development outcomes: the reported scores characterize the selected checkpoints on these tasks and do not estimate unseen-task performance or variation across runs. Evaluating generalization requires fixed curation and selection rules, untouched tasks, and repeated runs.

\paragraph{Preserving completed work and evaluating adaptation.}
Retaining verified initial successes makes the composed retry score monotonic by construction. This is a property of the execution record, while retention after a model update concerns the behavior of the updated policy. LoRA is therefore evaluated afresh on every task before retry. An aggregate improvement can coexist with per-task regressions, so these measurements do not establish the absence of forgetting.

\paragraph{Interaction budget and corrective supervision.}
A retry adds both environment interaction and task-specific guidance. An unguided second-attempt control is needed to distinguish the contribution of the lesson from that of another attempt. Initial and composed scores are therefore reported separately. Annotation cost and end-to-end runtime were not evaluated under a matched cross-model budget.

\paragraph{Extending the learning lifecycle.}
The present implementation uses assisted lesson preparation and selected batch updates. Extending it to autonomous enterprise learning would require lesson generation and reuse, selection of verified workflow examples, decisions about when to consolidate experience, and validation of each updated policy. Studying these decisions over successive operating periods would test whether the two mechanisms sustain improvement as enterprise workflows and environments change.

\section{Related Work}
\label{sec:related}

The enterprise learning problem addressed by \method spans two timescales: using failure feedback to recover a workflow and using accumulated verified trajectories to strengthen initial execution. We relate these requirements to research on reflection and memory, learning tool-use policies, model adaptation, and interactive-agent evaluation.

\paragraph{Feedback-guided reflection and revision.}
Reflexion~\cite{shinn2023reflexion} stores verbal reflections on task feedback for subsequent trials, while Self-Refine~\cite{autoprompt2024} iterates between generation, self-feedback, and refinement without additional parameter training. Huang et al.~\cite{huang2024selfcorrect} find that intrinsic self-correction without external feedback can fail to improve, or even degrade, performance on the reasoning settings they study. RISE~\cite{qu2024rise} instead learns multi-turn revision behavior through iterative data collection and fine-tuning. These studies motivate separating the source of corrective feedback from the learning of a revision policy. Experience-guided retry in \method uses recorded execution and verifier feedback plus human/agent-assisted lessons, permits one additional attempt on eligible failures, and measures recovery separately from the initial policy's score.

\paragraph{Experience, skills, and workflow memory.}
Voyager~\cite{wang2023voyager} combines an automatic curriculum, an executable skill library, and execution-feedback-driven refinement for open-ended Minecraft exploration. ExpeL~\cite{zhao2023expel} extracts natural-language insights from agent experiences and retrieves relevant experience at inference time without updating model parameters. Agent Workflow Memory~\cite{wang2024awm} induces reusable workflows from past trajectories and supplies them to agents tackling subsequent tasks. These methods make accumulated experience reusable across episodes. \method evaluates task-local guidance: each lesson conditions a retry of the corresponding model's own failed attempt. It pairs this immediate recovery mechanism with consolidation of selected workflow experience into the agent used for subsequent executions.

\paragraph{Self-training and self-directed adaptation.}
STaR~\cite{zelikman2022star} bootstraps reasoning by generating rationales, regenerating unsuccessful cases with access to correct answers, and fine-tuning on rationales that yield correct answers. ReST~\cite{gulcehre2023rest} alternates policy-generated data with reward-based offline improvement, with its original experiments focused on machine translation. SEAL~\cite{zweiger2025seal} generates its own fine-tuning data and update directives, learning self-edits through rewards from the adapted model's downstream performance. For the enterprise learning lifecycle studied here, \method uses supervised LoRA to consolidate selected successful and corrective workflow traces, with human/agent-assisted data curation. It pairs this consolidation with failure-guided execution, making a correction actionable without waiting for a model update.

\paragraph{Learning multi-turn tool use.}
UserRL~\cite{qian2025userrl} studies reinforcement learning for user-centric agents in simulated interactions, including the effects of reward assignment, trajectory scoring, and supervised cold starts. Critical-State RL~\cite{chen2026criticalstate} diagnoses which tool-use states are trainable by separating action-dependent reward variation from continuation noise, then applies contextual-bandit training at selected states. Salesforce Koa~\cite{chen2026koa} specializes an enterprise tool-use model through reinforcement learning on specification-driven interaction environments. Agent Lightning~\cite{luo2025agentlightning} decouples agent execution from reinforcement learning and provides trajectory interfaces and credit assignment. These works study how interaction data can improve the policy itself. Our four-condition evaluation separates initial task success after consolidating workflow experience from the additional recoveries obtained through failure-only retry.

\paragraph{Prompt optimization and inference-time harnesses.}
Promptomatix~\cite{murthy2025promptomatix} turns task descriptions into optimized prompts through synthetic data generation, prompting-strategy selection, and cost-aware refinement. AI4AI at Test-Time~\cite{qian2026ai4ai} studies whether a stronger builder model can construct inference-time harnesses that improve a weaker target model without parameter updates, including deterministic code, routing, and answer-format enforcement. Together, these works show why the prompt and execution harness must be treated as components of the evaluated system. Experience-guided retry changes guidance for a bounded second attempt, while LoRA changes the initial policy. Reporting these interventions separately helps identify where the observed gains enter the execution pipeline.

\paragraph{Parameter-efficient adaptation and forgetting.}
LoRA~\cite{hu2022lora} represents parameter updates with low-rank matrices. Biderman et al.~\cite{biderman2024loraforgets} characterize a tradeoff between learning and retention relative to full fine-tuning in code and mathematics adaptation experiments. Catastrophic forgetting and methods such as elastic weight consolidation~\cite{kirkpatrick2017ewc} concern the behavior of an updated model on previously learned tasks. \method retains verified initial successes when composing the retry score. This preserves completed outcomes, while policy retention concerns fresh behavior after adaptation. We therefore report the adapted model's initial-pass performance separately from completion after retry.

\paragraph{Tool interfaces, coordination, and routing.}
ReAct~\cite{yao2023react} interleaves reasoning with environment actions; SWE-agent~\cite{sweagent2024} and OpenHands~\cite{wang2024opendevin} develop interfaces and platforms for software-engineering agents. AutoGen~\cite{autogen2024} and Magentic-One~\cite{magneticone2024} study coordination among multiple agents. xRouter~\cite{qian2025xrouter} learns whether to answer directly or invoke other models using a cost-aware reinforcement-learning objective. These approaches can improve the surrounding problem-solving system through interface design, delegation, or model selection. The present experiments use one Terminus-2 solver per attempt and a fixed failure-only retry rule, so their measured gains concern adaptation and retry within that execution setting.

\paragraph{Interactive benchmarks and evaluation practice.}
SWE-bench~\cite{jimenez2024swebench} evaluates repository-level issue resolution, while Terminal-Bench and Harbor~\cite{terminalbench2025,harbor2025} provide the terminal tasks and containerized execution framework used here. LoCoBench-Agent~\cite{qiu2025locobenchagent} evaluates multi-turn, long-context software engineering with measures of comprehension, tool use, and efficiency. MCPEval~\cite{liu2025mcpeval} uses MCP-based task generation and verification to assess agents across interactive application domains. AI Agents That Matter~\cite{kapoor2024agents} emphasizes joint evaluation of accuracy and cost, adequate holdouts, and reproducibility. These perspectives motivate reporting task identities, retry budgets, checkpoint selection, and result provenance alongside success rates.

\section{Conclusion}
\label{sec:conclusion}

Enterprise agents need to learn from the work they perform: failure feedback should help recover an unsuccessful workflow, and accumulated verified experience should strengthen the capability brought to the next execution. \method connects these requirements through two complementary stages. \emph{Experience-guided execution} turns a failed attempt into actionable guidance with fixed model parameters. \emph{Experience consolidation} curates successful and corrective workflow trajectories for periodic LoRA updates, aiming to improve initial execution as useful experience accumulates.

On the fixed 50-task development set, experience-guided retry improves both historical GPT conditions. The selected Qwen adapters improve initial success by 2 to 4 percentage points, and combining consolidation with retry produces the highest within-model success rates: 68\%, 74\%, and 56\%. These development results illustrate complementary improvements in initial execution and failure recovery. \method organizes the two mechanisms into a learning lifecycle for enterprise agents, connecting the immediate use of operational feedback with the accumulation of workflow capability over time.

\clearpage
\bibliographystyle{unsrtnat}
\begingroup
\small
\raggedright
\setlength{\bibsep}{4pt plus 1pt}
\bibliography{ref}
\endgroup
\clearpage
\appendix

\section{Development Tasks and Time Limits}
\label{app:tasks}

Table~\ref{tab:tasks} lists the 50 development tasks and their timeout multipliers. Each task's official time limit is multiplied by the listed factor, with the resulting limit held fixed across model conditions and eligible retries.

\begin{table}[htbp]
\centering
\footnotesize
\caption{The 50-task development set and timeout multipliers. Limit denotes the multiplier applied to each task\textquotesingle s official time limit. Tasks are listed alphabetically down each half.}
\label{tab:tasks}
\begin{tabular}{@{}lclc@{}}
\toprule
\textbf{Task} & \textbf{Limit} & \textbf{Task} & \textbf{Limit} \\
\midrule
\texttt{build-cython-ext} & $1\times$ & \texttt{merge-diff-arc-agi-task} & $1\times$ \\
\texttt{cancel-async-tasks} & $5\times$ & \texttt{modernize-scientific-stack} & $5\times$ \\
\texttt{chess-best-move} & $5\times$ & \texttt{mteb-leaderboard} & $1\times$ \\
\texttt{cobol-modernization} & $5\times$ & \texttt{mteb-retrieve} & $1\times$ \\
\texttt{code-from-image} & $1\times$ & \texttt{multi-source-data-merger} & $5\times$ \\
\texttt{configure-git-webserver} & $5\times$ & \texttt{nginx-request-logging} & $5\times$ \\
\texttt{constraints-scheduling} & $5\times$ & \texttt{openssl-selfsigned-cert} & $5\times$ \\
\texttt{count-dataset-tokens} & $1\times$ & \texttt{overfull-hbox} & $1\times$ \\
\texttt{crack-7z-hash} & $5\times$ & \texttt{password-recovery} & $5\times$ \\
\texttt{custom-memory-heap-crash} & $1\times$ & \texttt{polyglot-c-py} & $1\times$ \\
\texttt{db-wal-recovery} & $5\times$ & \texttt{prove-plus-comm} & $5\times$ \\
\texttt{distribution-search} & $5\times$ & \texttt{pypi-server} & $5\times$ \\
\texttt{dna-insert} & $1\times$ & \texttt{pytorch-model-cli} & $1\times$ \\
\texttt{extract-elf} & $5\times$ & \texttt{pytorch-model-recovery} & $1\times$ \\
\texttt{financial-document-processor} & $1\times$ & \texttt{qemu-alpine-ssh} & $1\times$ \\
\texttt{fix-git} & $5\times$ & \texttt{qemu-startup} & $1\times$ \\
\texttt{gcode-to-text} & $5\times$ & \texttt{raman-fitting} & $5\times$ \\
\texttt{git-leak-recovery} & $5\times$ & \texttt{regex-log} & $5\times$ \\
\texttt{git-multibranch} & $5\times$ & \texttt{reshard-c4-data} & $1\times$ \\
\texttt{headless-terminal} & $5\times$ & \texttt{sanitize-git-repo} & $5\times$ \\
\texttt{hf-model-inference} & $1\times$ & \texttt{sparql-university} & $5\times$ \\
\texttt{kv-store-grpc} & $5\times$ & \texttt{sqlite-db-truncate} & $5\times$ \\
\texttt{large-scale-text-editing} & $1\times$ & \texttt{sqlite-with-gcov} & $5\times$ \\
\texttt{largest-eigenval} & $1\times$ & \texttt{tune-mjcf} & $1\times$ \\
\texttt{log-summary-date-ranges} & $5\times$ & \texttt{vulnerable-secret} & $5\times$ \\
\bottomrule
\end{tabular}
\end{table}

\clearpage

\section{Experience Consolidation Settings}
\label{app:training}

Table~\ref{tab:training} lists the selected training configurations for consolidating verified workflow experience into the initial policy.

\begin{table}[htbp]
\centering
\small
\setlength{\tabcolsep}{5pt}
\caption{Selected checkpoint training settings. Batch denotes effective batch size. Max length is the training sequence limit, distinct from the inference context budget.}
\label{tab:training}
\begin{tabular}{lcccccc}
\toprule
\textbf{Model} & \textbf{Step} & \textbf{Rank/$\alpha$} & \textbf{LR} & \textbf{Epochs} & \textbf{Batch} & \textbf{Max length} \\
\midrule
Qwen3.6 & 9 & 16/32 & $10^{-4}$ & 3 & 4 & 8,192 \\
Qwen3.8 & 64 & 8/16 & $2\!\times\!10^{-5}$ & 1 & 8 & 32,768 \\
Qwen3-Coder-Next & 124 & 8/16 & $10^{-5}$ & 2 & 8 & 32,768 \\
\bottomrule
\end{tabular}
\end{table}

Qwen3.6 targets \texttt{q\_proj}, \texttt{k\_proj}, \texttt{v\_proj}, and \texttt{o\_proj}, with dropout 0.05. The Qwen3.8 native adapter has 304 modules, 608 factors, and 23,760,896 trainable parameters; Qwen3-Coder-Next has 156 modules, 312 factors, and 8,570,880 trainable parameters. Both use dropout 0.05 and BF16 settings. Their model-specific native adapter mappings include linear-attention projections.

\end{document}